\documentclass[10pt,conference]{IEEEtran}

\usepackage{cite}
\usepackage{amsmath,amssymb,amsfonts}
\usepackage{algorithmic}
\usepackage{graphicx}
\usepackage{booktabs}
\usepackage{colortbl}
\usepackage{textcomp}
\usepackage{xcolor}
\definecolor{findingblue}{RGB}{25,25,140}
\newcommand{\finding}[1]{\textcolor{findingblue}{\textbf{\textit{#1}}}}
\newcommand{\findinglabel}[1]{\textbf{\textsc{#1}:}}
\usepackage{microtype}
\def\BibTeX{{\rm B\kern-.05em{\sc i\kern-.025em b}\kern-.08em
    T\kern-.1667em\lower.7ex\hbox{E}\kern-.125emX}}

\usepackage[T1]{fontenc}
\usepackage{xurl}
\usepackage[hidelinks]{hyperref}
\ifdefined\pdfglyphtounicode
  \input{glyphtounicode}
\fi
\hypersetup{pdftitle={Discovering Open Source Software for Social Good with LLM Agents: A Curated Dataset},pdfauthor={Mohamed Ouf, Ayomikun Odumuyiwa, Mariam Guizani},pdflang={en-US}}

\begin{document}

\title{Discovering Open Source Software for Social Good with LLM Agents: A Curated Dataset}
\author{\IEEEauthorblockN{Mohamed Ouf}
\IEEEauthorblockA{\textit{Queen's University} \\
Kingston, Canada \\
24blr2@queensu.ca}
\and
\IEEEauthorblockN{Ayomikun Odumuyiwa}
\IEEEauthorblockA{\textit{Queen's University} \\
Kingston, Canada \\
ayomikunodumuyiwa@gmail.com}
\and
\IEEEauthorblockN{Mariam Guizani}
\IEEEauthorblockA{\textit{Queen's University} \\
Kingston, Canada \\
mariam.guizani@queensu.ca}}

\maketitle
\begin{abstract}
Open Source Software for Social Good (OSS4SG) projects address societal challenges such as healthcare, education, and community safety. Recent studies show that OSS4SG communities retain contributors better than conventional OSS, but these findings rest on the same 437 projects from two nomination-based directories. Expanding this set requires judging each candidate's social purpose and intended beneficiaries, a manual task that does not scale.

We propose an automated pipeline in which large language model (LLM) agents investigate each repository, decide whether it is OSS4SG, assign Sustainable Development Goal (SDG) labels, and record the evidence. We evaluate it on known OSS4SG projects and apply it to 10,000 projects mined from GitHub.

The pipeline identifies 93\% of known OSS4SG projects and recovers 77\% of their SDG labels (22\% precision). Manual review confirms 450 new OSS4SG projects. Among the 166 pipeline-accepted projects with enough activity to measure, the median repeat contributor share (contributors with more than one commit) is 75.0\%, matching the 74.9\% of known OSS4SG projects. We release the dataset, a public submission service that awards evidence-backed OSS4SG badges, and a replication package.

\end{abstract}

\begin{figure*}[t]
\centering
\includegraphics[width=\textwidth]{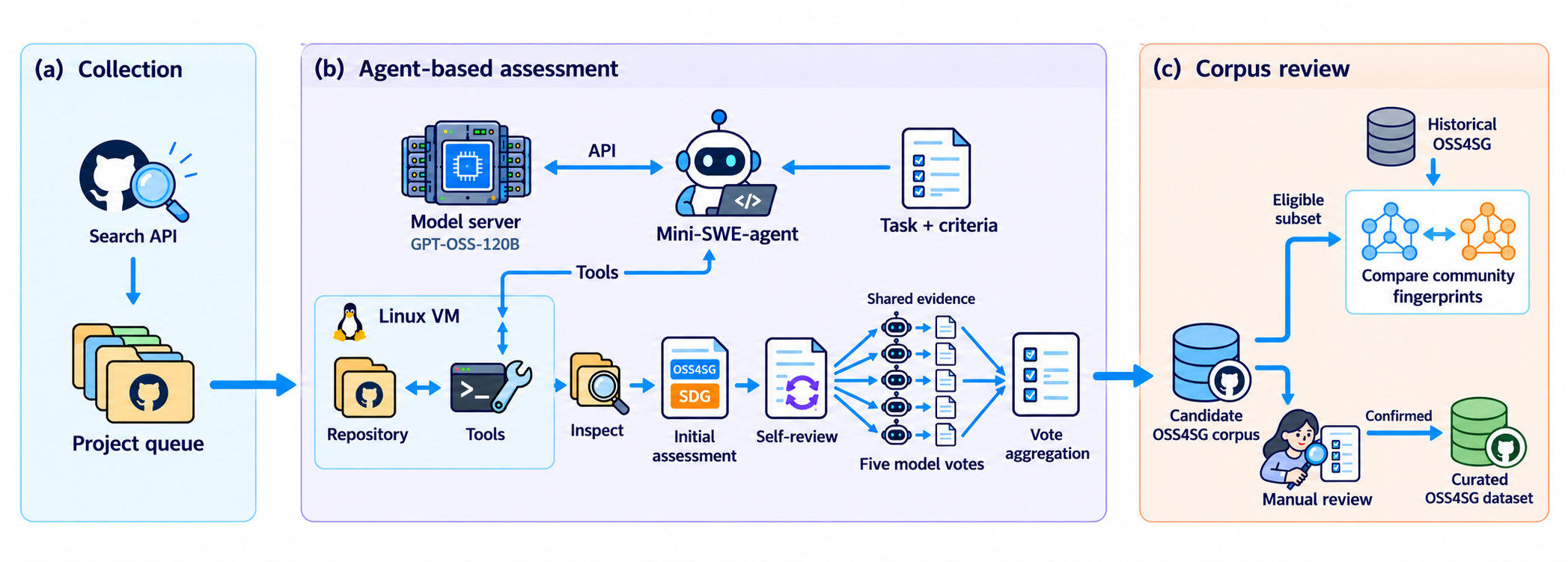}
\caption{Overview of our method: (a) project collection, (b) the three-stage agent assessment (initial assessment, self-review, and voting), and (c) corpus review. Manual review decides dataset inclusion, and community fingerprints characterize eligible projects.}
\label{fig:methodology}
\end{figure*}

\section{Introduction}
\label{sec:introduction}
Open Source Software (OSS) projects driven by societal impact rather than technical advancement or career growth form a distinct category known as OSS for Social Good (OSS4SG)~\cite{huang2021fingerprints,ouf2026typology}.
These projects address societal challenges such as healthcare, education, and community safety. To study OSS4SG, Huang et al.~\cite{huang2021fingerprints} collected projects from two nomination-based directories, Ovio and Digital Public Goods. Ovio labels projects with seven social-good topics, while Digital Public Goods uses the United Nations' 17 Sustainable Development Goals (SDGs). The resulting dataset contains 437 projects with valid GitHub links, each labeled with an Ovio topic, an SDG, or both.

Prior work uses this dataset to show that mission-driven communities differ from conventional OSS~\cite{ouf2026thesis}. Ouf et al. report that 63.4\% of OSS4SG projects form stable, ``sticky'' communities, whereas 75.4\% of conventional OSS projects are ``magnetic'' and experience high contributor turnover~\cite{ouf2026community}. Their follow-up study reports that OSS4SG projects retain contributors at 2.2 times the rate of conventional OSS, with a 19.6\% higher probability of contributors reaching core status~\cite{ouf2026newcomers}. While these studies reveal how social mission shapes OSS4SG communities, they rely on the same nominated dataset. Whether their findings extend to OSS4SG projects outside these directories remains unknown.

To address this gap, we propose an automated pipeline that uses large language model (LLM) agents to identify OSS4SG projects. Deciding whether a project is OSS4SG requires judging the societal issue it addresses and whom it intends to benefit~\cite{huang2021fingerprints}.

Tool-using agents can make this judgment from the repository itself~\cite{yao2023react}. Our pipeline (1) investigates each repository and records the evidence behind each decision, (2) assigns an OSS4SG status and SDG labels from this evidence, and (3) decides each label with five LLM voters.

We frame our investigation around the following questions:

\noindent\textbf{RQ1.} \textit{How well does our pipeline identify known OSS4SG projects and their SDGs?}

Our pipeline identifies 93\% of known OSS4SG projects and recovers 77\% of their SDG labels. However, SDG precision is lower (22\%), as the pipeline assigns SDGs beyond those in the known labels.

\noindent\textbf{RQ2.} \textit{How many new OSS4SG projects does our pipeline find, and how do their communities compare with those of known OSS4SG projects?}

Applying the pipeline to 10,000 mined OSS projects, followed by manual review, yields 450 confirmed OSS4SG projects. Among the 166 pipeline-accepted projects with enough activity to measure, the median repeat contributor share (75.0\%) matches that of known OSS4SG projects (74.9\%)~\cite{ouf2026newcomers}, while the median shares of core and recently active contributors are higher.

Our research contributes the following:

\begin{enumerate}
\item We curate a dataset of 450 new, manually confirmed OSS4SG projects, each with SDG labels and supporting repository evidence.
\item We develop an automated pipeline of LLM agents that identifies OSS4SG projects and their SDGs from repository contents, recovering 93\% of known OSS4SG projects in the dataset of Huang et al.~\cite{huang2021fingerprints}.
\item We launch a public submission service where any maintainer can have a project assessed and, if accepted, receive a README badge linked to an evidence-backed certificate.
\item We provide an open replication package, including data snapshots, code, prompts, and analysis scripts~\cite{oss4sg2026replication}.
\end{enumerate}

\phantomsection\label{sec:introduction-end}

\section{Related Work}
\label{sec:related-work}
Research on OSS4SG shows that its contributors are driven by social impact rather than career benefits~\cite{huang2021fingerprints}. Huang et al.~\cite{huang2021fingerprints} base this finding on 21 semi-structured interviews and a survey of 517 contributors. They also report that OSS4SG contributors struggle to find a project to contribute to. Fang et al.~\cite{fang2023students} follow 1,361 students over four years and report higher pull request acceptance rates in OSS4SG projects.

Contributor turnover threatens the sustainability of OSS projects. Steinmacher et al.~\cite{steinmacher2015barriers} identify social barriers that newcomers face when placing their first contribution. Pinto et al.~\cite{pinto2016casual} report that nearly half of the contributors in their sample make only one commit. Ouf and Guizani~\cite{ouf2026sameproject} find that newcomers who join through contribution events such as Google Summer of Code become core contributors more often than those who join on their own (12.1\% vs. 9.6\%). Ferreira et al.~\cite{ferreira2020turnover} show that projects with unstable communities take longer to resolve issues and implement enhancements. We test whether the stable communities that Ouf et al. report for OSS4SG~\cite{ouf2026community,ouf2026newcomers} also hold for new OSS4SG projects.

Curating GitHub datasets requires checking what each repository contains. Kalliamvakou et al.~\cite{kalliamvakou2014perils} document repositories used for file storage rather than software development. Munaiah et al.~\cite{munaiah2017curating} distinguish engineered software projects using evidence of development practices. LLMs can reduce the cost of labeling such datasets. Ding et al.~\cite{ding2023annotator} report that sentiment classifiers trained on GPT-3 labels come within 0.72 accuracy points of those trained on human labels. LLMs can also infer intent from source code: Ouf et al.~\cite{ouf2025userstories} report that five LLMs recover user stories from C++ code with an average F1 score of 0.8 for code up to 200 NLOC. Ouf and colleagues also apply machine learning outside software engineering: to injury prevention in physical fitness~\cite{ouf2024visionpf}, exercise videos~\cite{ouf2022pushup}, EEG signals~\cite{hussein2026eeg}, image translation~\cite{hussein2026cyclegan}, and underwater communication~\cite{ouf2024ris}. Their other work reviews digital twins for maritime maintenance~\cite{soliman2024digitaltwin} and builds a sensor-based device that encourages healthy desk habits~\cite{ouf2026focusbuddy}.

The closest work to ours, by Fang et al.~\cite{fang2026contribution}, applies GPT-4 to GitHub project descriptions and manually verifies 1,672 OSS4SG projects. A description alone may not reveal what a project does or whom it intends to benefit. Our pipeline instead inspects repository contents, assigns SDG labels, and records the evidence behind each decision.

\phantomsection\label{sec:related-work-end}

\section{Methodology}
\label{sec:methodology}
This section details our datasets, our three-stage assessment pipeline, and the analyses for each research question. Figure~\ref{fig:methodology} summarizes the process.
\subsection{Datasets}

To evaluate our pipeline, we use the OSS4SG dataset of Huang et al.~\cite{huang2021fingerprints} as ground truth. To discover new OSS4SG projects, we mine 10,000 OSS projects from GitHub. These projects are unlabeled.

\subsection{Assessment Pipeline}

GPT-OSS-120B~\cite{openai2025gptoss}, an open-weight reasoning model, powers all our experiments. We choose an open-weight model to address the reproducibility threat that closed models pose to LLM-based software engineering research~\cite{sallou2024breaking}. Using a single LLM keeps results comparable across methods and stages. We serve it through vLLM~\cite{kwon2023vllm} on our lab server with two NVIDIA L40S GPUs.

To establish a baseline, we classify each project with a single zero-shot prompt~\cite{brown2020fewshot}, since LLMs can outperform crowd workers in text annotation~\cite{gilardi2023annotation}. We test two prompt variants: (1) documents only, with the README and documentation, and (2) documents + commit messages, which adds up to 80 evenly spaced commit messages. Both variants answer yes or no for OSS4SG and for each SDG, with a justification.

To understand each project beyond its documentation, we run the LLM as an agent that investigates the project's repository. An LLM agent repeats a loop: it reasons, acts, and observes the result~\cite{yao2023react}. SWE-agent applies this loop to software repositories~\cite{yang2024sweagent}. We adopt mini-SWE-agent\footnote{\url{https://github.com/SWE-agent/mini-swe-agent}}, a minimal agent from the SWE-agent team whose only action is a bash command. Every step is thus a single command and its output, so anyone can inspect and replay the full investigation. Commands run in a virtual machine (VM), and each output becomes the LLM's next observation. The agent repeats this loop until it submits an answer.

To prevent contamination between projects, we assess each project in a fresh Ubuntu 24.04 VM, built from the same read-only base image with Git and Python. The VM shares no folders with the server, and credentials and logs stay outside it, so the agent cannot alter its own records. Each project also starts a new agent conversation. The VM has outbound network access to clone the repository. Once the agent finishes, we delete the VM.

The agent's prompt, released in full in the replication package~\cite{oss4sg2026replication}, defines one task: decide whether the project is OSS4SG and which of the 17 SDGs~\cite{un2015agenda} it addresses. We define OSS4SG as software intended to contribute to a societal problem or beneficiary group~\cite{huang2021fingerprints}. To ground the SDG decisions, the prompt includes an SDG guide and the official United Nations targets of each goal. The prompt imposes no checklist, so the agent decides what to inspect and when it has enough evidence. The agent answers yes or no for OSS4SG and for each SDG, with its justification. This answer is the initial assessment, the first of three stages.

Self-review is the second stage. Following Self-Refine~\cite{madaan2023selfrefine}, we ask the agent to critique and revise its initial assessment. The agent keeps the same conversation and VM, so it can inspect the repository further before it submits its reviewed assessment.

Voting is the third stage: five voters decide the final labels of each project. Each voter is an LLM judge~\cite{zheng2023judge} that sees both assessments and the command outputs the agent observed. Voters cannot run commands or see each other's votes, and each casts a yes or no vote for OSS4SG and for each SDG. As in self-consistency~\cite{wang2023selfconsistency}, we sample the five voters from the same LLM and decide each label by majority vote. To limit false positives when discovering new projects, we adopt devil's advocacy~\cite{schweiger1986devil,chiang2024devil}. In discovery, every voter also argues against the OSS4SG decision, and a project is accepted as OSS4SG only by a unanimous vote.

\subsection{RQ1: Recovering Known Labels}
\label{sec:evaluation}

To answer RQ1, we compare both prompt variants and all three pipeline stages on the same projects against the labels of Huang et al.~\cite{huang2021fingerprints}. Since the dataset has no negative examples, we report only recall for OSS4SG identification. For SDG classification, we report micro-averaged precision, recall, and F1~\cite{sokolova2009measures}. The SDG labels are incomplete, so a valid but unlabeled SDG counts as an error and our SDG precision is a lower bound.

\subsection{RQ2: Dataset and Community Characteristics}

To answer RQ2 (discovery), we run the full pipeline on all mined projects. We then manually review every project that the pipeline accepts as OSS4SG, and only confirmed projects enter the curated dataset. The replication package records every review decision~\cite{oss4sg2026replication}.

To compare the communities of new and known OSS4SG projects, we compute the community measures of Ouf et al.~\cite{ouf2026community,ouf2026newcomers} on every pipeline-accepted project. The measures cover turnover (joining and leaving rates), core structure (core contributor share and monthly core transition rate, the entry into the core group), participation (repeat contributor share and recently active share), and concentration (Gini contribution inequality and commit-based bus factor). We compute them from default-branch commit histories collected up to 18 October 2026. We reuse their implementations, including identity resolution, quarterly (91.25-day) windows for joining and leaving, and a minimum of 10 commits and three contributors per project~\cite{oss4sg2026replication}. We compare each measure descriptively with the OSS and OSS4SG reference values of Ouf et al.

To assess community stability, we adopt the quadrant model of Ferreira et al.~\cite{ferreira2020turnover}, as Ouf et al. do~\cite{ouf2026community}. Each project's average joining and leaving rates place it in one of four quadrants: stable (low joining, low leaving), unstable (high joining, high leaving), attractive (high joining, low leaving), or unattractive (low joining, high leaving). We use the reference medians of Ouf et al. as thresholds, so new and known projects share the same quadrant boundaries. Projects without a complete quarterly window have no rates and are excluded from this analysis.

We release the curated dataset, with each project's SDG labels and evidence, together with the replication package on \href{https://doi.org/10.5281/zenodo.23481751}{Zenodo}~\cite{oss4sg2026replication}. As Huang et al. recommend~\cite{huang2021fingerprints}, our submission service\footnote{\url{https://oss4sg.tunedtiger1024.chatgpt.site/}} lets any maintainer assess a repository under the same unanimous rule and, if it is accepted, display a README badge that links to its evidence-backed certificate.

\phantomsection\label{sec:methodology-end}

\section{Results}
\label{sec:results}
\subsection{RQ1: Recovering Known Labels}

\begin{table}[!ht]
\centering
\caption{RQ1 results on the dataset of Huang et al. (\%).}
\label{tab:rq1-results}
\footnotesize
\setlength{\tabcolsep}{2pt}
\renewcommand{\arraystretch}{1.0}
\begin{tabular*}{0.85\columnwidth}{@{\extracolsep{\fill}}lrrrr@{}}
\toprule
Method / stage & \multicolumn{1}{c}{OSS4SG} & \multicolumn{3}{c}{SDG} \\
\arrayrulecolor{black!40}
\cmidrule[0.1pt](lr){3-5}
\arrayrulecolor{black}
 & R & P & R & F1 \\
\midrule
\multicolumn{5}{@{}l}{\textit{Zero-shot prompting}} \\
\quad Documents only & 46 & 13 & 46 & 21 \\
\quad Documents + commit messages & 54 & 13 & 46 & 21 \\
\arrayrulecolor{black!40}
\cmidrule[0.1pt](l{1.5em}r{1.5em}){1-5}
\arrayrulecolor{black}
\multicolumn{5}{@{}l}{\textit{Agent pipeline}} \\
\quad Initial assessment & 85 & \textbf{23} & 76 & \textbf{35} \\
\quad After self-review & 89 & 22 & 76 & 34 \\
\quad After voting & \textbf{93} & 22 & \textbf{77} & 34 \\
\bottomrule
\end{tabular*}
\par\vspace{2pt}
\parbox{0.85\columnwidth}{\footnotesize\raggedright
OSS4SG: recall (R). SDG: micro-averaged precision (P), recall (R), and F1. Agent stages are cumulative. Best values in bold.}
\end{table}

\findinglabel{OSS4SG identification} \finding{Our pipeline identifies 93\% of the known OSS4SG projects, while zero-shot prompting identifies at most 54\%} (see Table~\ref{tab:rq1-results}). This likely results from the agent inspecting the repository beyond its documentation. Self-review and voting each add four points to the 85\% of the initial assessment.

\findinglabel{SDG classification} \finding{Our pipeline recovers 77\% of the known SDG labels, compared with 46\% for zero-shot prompting, but with low precision (22\%).} Neither commit messages nor the later pipeline stages improve the SDG results. This low precision may be attributed to the incomplete labels of Huang et al. (see Section~\ref{sec:evaluation}).

\subsection{RQ2: Dataset and Community Characteristics}

\findinglabel{Discovery} \finding{Our pipeline finds 450 new OSS4SG projects among 10,000 mined projects}, all confirmed by manual review.

\begin{figure}[!ht]
\centering
\includegraphics[width=0.85\columnwidth]{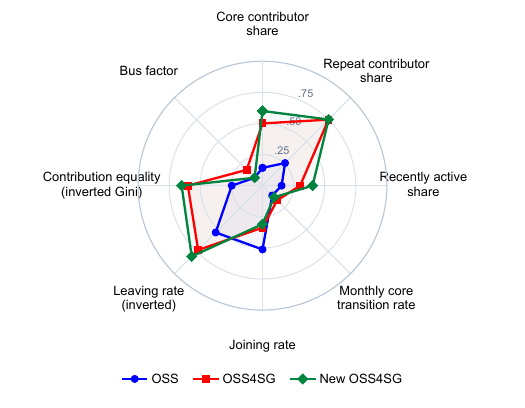}
\caption{RQ2: Community fingerprint of conventional OSS, known OSS4SG, and new OSS4SG projects. Fixed reference scales map values to 0--1, and the leaving-rate and Gini axes are inverted.}
\label{fig:rq2-fingerprint}
\end{figure}

\findinglabel{Community} \finding{New OSS4SG communities resemble known OSS4SG communities rather than conventional OSS} (see Figure~\ref{fig:rq2-fingerprint}). For example, their median repeat contributor share is 75.0\%, compared with 74.9\% in known OSS4SG and 43.4\% in conventional OSS. Their median leaving rate is 10.7\%, compared with 13.7\% in known OSS4SG and 22.1\% in conventional OSS. Only their median bus factor of two matches conventional OSS rather than OSS4SG (three).

\begin{figure}[!ht]
\centering
\includegraphics[width=\columnwidth]{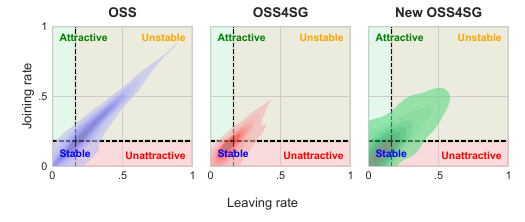}
\caption{RQ2: Joining and leaving rates of conventional OSS, known OSS4SG, and new OSS4SG projects. Dashed lines mark the reference medians. Only the main density region is shown.}
\label{fig:rq2-stability}
\end{figure}

\findinglabel{Stability} \finding{Most new OSS4SG projects form stable communities, with low joining and leaving rates} (see Figure~\ref{fig:rq2-stability}). The density peak of the 191 plotted projects falls below both reference medians (18.2\% joining and 16.4\% leaving).

\section{Discussion}
\label{sec:discussion}
Our findings show that an LLM agent can extend OSS4SG research beyond nomination-based directories. Our pipeline recovers 93\% of the known OSS4SG projects and finds 450 new ones whose communities resemble them, suggesting that the community patterns of Ouf et al. hold beyond these directories. However, community resemblance does not prove a social purpose, so manual review, not community measures, decides inclusion in our dataset.

Researchers who classify repositories with LLMs gain more from agentic investigation than from richer prompts. Adding commit messages raises recall by eight points, whereas investigating the repository raises it by a further 39 points. The documents-only prompt misses about half of the known OSS4SG projects, suggesting that many projects do not state their social purpose in their documentation. For SDGs, the extra labels the pipeline assigns may include valid goals that the known labels miss, motivating expert validation.

Our pipeline also lowers the barrier for OSS4SG projects to gain recognition. Today, recognition by the Digital Public Goods Alliance requires an application by an authorized representative and a technical review that aims to finish within 30 days~\cite{dpga2026submission}. Our submission service instead assesses any repository on demand and returns an evidence-backed badge. This visibility matters, since OSS4SG projects are less popular than conventional OSS~\cite{ouf2026community}, and highlighting OSS4SG projects increases student contributions to them~\cite{fang2023students}. Directories can also use the service to pre-screen candidates for their reviewers.

\section{Threats to Validity}
\label{sec:threats}
Like any empirical study, our work has limitations, which we mitigate as follows.

\textbf{Internal validity.} The LLM, with a knowledge cutoff of June 2024~\cite{openai2025gptoss}, may have memorized the 2021 labels of Huang et al.~\cite{huang2021fingerprints}. Yet the same LLM, prompted zero-shot, identifies at most 54\% of the projects, suggesting that the 93\% stems from investigating the repository. Discovery projects have no published labels to memorize. The VM needs outbound access for cloning, which could let the agent consult external sources. To mitigate this, the prompt keeps the agent on its assigned project, and we record every command for audit~\cite{oss4sg2026replication}. Sampling five voters with recorded seeds limits nondeterminism.

\textbf{Construct validity.} RQ1 contains only OSS4SG projects and uses majority voting, so it cannot show false acceptances under the stricter unanimous rule of discovery. Discovery therefore requires a unanimous devil's-advocate vote and manual review of every accepted project.

\textbf{External validity.} Results may differ for other LLMs, for other platforms, and for small or inactive projects, which the community measures exclude. Our open-weight model, released materials~\cite{oss4sg2026replication}, and reuse of the thresholds of Ouf et al.~\cite{ouf2026community} support replication and comparison.

\section{Conclusion and Future Work}
\label{sec:conclusion}
We present an agentic LLM pipeline that identifies 93\% of known OSS4SG projects. Applied to 10,000 GitHub projects, it yields 450 new, manually confirmed OSS4SG projects whose communities resemble those of known OSS4SG projects. We release the dataset, the pipeline as a public submission service, and a replication package~\cite{oss4sg2026replication}. In future work, we plan to extend discovery with repeated searches and review rejected projects to find missed OSS4SG projects.

\bibliographystyle{IEEEtran}
\bibliography{main}
\end{document}